\documentclass[prfluids,twocolumn,superscriptaddress,nofootinbib,longbibliography]{revtex4-2}
\usepackage{amsmath,amssymb,bm}
\usepackage{graphicx}
\usepackage[dvipsnames]{xcolor}
\usepackage[colorlinks=true,linkcolor=MidnightBlue,citecolor=MidnightBlue,urlcolor=MidnightBlue]{hyperref}

\newcommand{\E}{\mathbb{E}}
\newcommand{\dd}{\mathrm{d}}
\newcommand{\Rh}{R_h}
\newcommand{\CV}{\mathrm{CV}}
\newcommand{\Ub}{U_b}

\newcommand{\Lop}{\mathcal{L}}

\begin{document}

\title{Wall-bounded flows as first-passage problems:\\ the mean velocity as the residence time of momentum}

\author{Amilcare Porporato}
\affiliation{Department of Civil and Environmental Engineering and High Meadows Environmental Institute, Princeton University, Princeton, New Jersey 08544, USA}

\date{\today}

\begin{abstract}
In a statistically steady flow driven by a mean pressure gradient through a channel or a pipe, mean streamwise momentum is injected uniformly in the fluid and removed at the walls. As a result, the mean momentum balance has the structure of an age balance, and the mean velocity is proportional to the time from injection to wall contact. Computing the mean velocity as a first-passage problem gives exact identities, valid for any cross-stream motion, that link residence times to the shear stress, the bulk velocity and the friction coefficient. Solvable jump--diffusion models reproduce the laminar profiles, surface renewal and eddy diffusion, and a hierarchy of wall-attached jumps gives an exact logarithmic law and reproduces the smooth-wall friction laws well. We also discuss how rough walls turn boundary absorption into volumetric absorption, which leads to the fully rough regime.
\end{abstract}

\maketitle

\section{Introduction}
\label{sec:intro}

The mean velocity profile of a pressure-driven flow in a channel or a pipe results from the balance between the driving pressure gradient and the cross-stream transport of streamwise momentum by fluid parcels. How to describe the wandering of these parcels has been a central question since Prandtl's mixing-length hypothesis~\cite{Prandtl1925} and Townsend's attached eddies~\cite{Townsend1976,MarusicMonty2019}. Lagrangian stochastic and PDF models~\cite{Thomson1987,Pope2000,DreebenPope1998} follow it explicitly, and nonlocal closures~\cite{Stull1984,Kerstein1999,SongKarniadakis2021} allow it to proceed by finite jumps, whose transport operator simulations now measure directly~\cite{ParkMani2024}. The Navier--Stokes equations themselves admit an exact representation by noisy Lagrangian trajectories stopped at solid boundaries~\cite{ConstantinIyer2008,ConstantinIyer2011}, which has shed light on vorticity generation, drag and scalar dissipation in wall-bounded flows~\cite{EyinkGuptaZaki2020a,EyinkGuptaZaki2020b,Eyink2021,DrivasEyink2017}.

In a statistically steady flow driven by a mean pressure gradient, streamwise momentum is \emph{injected uniformly} in the fluid and \emph{removed at the walls}. Consequently, as we will show, the mean momentum balance has exactly the structure of the balance of \emph{age} in tracer-age theory~\cite{CalabresePorporato2015,PorporatoCalabrese2015,Delhez1999,HallHaine2002}. The mean velocity is then the pressure gradient times the mean age of suitable carriers, and computing it becomes a first-passage problem~\cite{Redner2001}. Since several theorems of first-passage theory hold for arbitrary stationary processes, many of our results do not depend on the details of the cross-stream motion: they are exact identities linking the wall shear stress, the bulk velocity, the total stress profile and the friction factor to crossing rates, residence times and excursion lengths between wall contacts. In laminar flow the carriers are the fluid particles diffusing with the molecular viscosity, and the Poiseuille paraboloid is the mean exit time of Brownian motion from the cross-section. In turbulent flow the fluid particles still carry the age exactly, but momentum only approximately, because pressure passes momentum from one particle to another and the analogy then holds only at the mean level.

\section{Mean momentum balance}
\label{sec:balance}

Consider an incompressible, fully developed flow along a straight duct of constant cross-section $\mathcal{A}$ (area $A_c$, wetted perimeter $P$), driven by a constant mean pressure gradient. We write
\begin{equation}
G \equiv -\frac{1}{\rho}\frac{\dd P_0}{\dd x} > 0
\label{eq:G}
\end{equation}
for the driving force per unit mass. Throughout, $x$ is the streamwise direction, $y$ the distance from the nearest wall and $z$ the spanwise direction; $\nu$ is the kinematic viscosity, $\rho$ the density, overbars or capitals denote ensemble (or equivalently time and homogeneous-direction) averages, and primes denote fluctuations. All statistics are independent of $x$ (and, for the channel, of $z$), the mean cross-stream velocity vanishes, and the mean streamwise velocity $U$ depends only on the cross-stream coordinates and, during transients such as the start-up from rest, on time. Averaging the streamwise Navier--Stokes equation gives the exact balance
\begin{equation}
\begin{gathered}
\frac{\partial U}{\partial t} + \nabla_\perp\cdot\bm{J} = G, \qquad U=0 \ \text{at the walls},\\
\bm{J} = -\nu\nabla_\perp U + \overline{u'\bm{v}'_\perp},
\end{gathered}
\label{eq:balance}
\end{equation}
where $\nabla_\perp$ acts in the cross-section and $\bm{J}$ is the cross-stream flux of streamwise momentum per unit mass, with a molecular and a turbulent part; $-\bm{J}$ is the total, viscous plus turbulent, shear stress (divided by $\rho$) acting on a surface normal to the cross-section.

For two parallel walls a distance $2h$ apart, with $y$ the distance from the lower wall, Eq.~\eqref{eq:balance} integrates to
\begin{equation}
\nu\frac{\dd U}{\dd y} - \overline{u'v'} = G\,(h-y),
\label{eq:balance_channel}
\end{equation}
where $v$ is the wall-normal velocity. For a circular pipe of radius $R$, with $r$ the distance from the axis,
\begin{equation}
-\nu\frac{\dd U}{\dd r} + \overline{u'v_r'} = \frac{G\,r}{2}.
\label{eq:balance_pipe}
\end{equation}
In both cases the total stress at a section equals $G$ times the ratio between the volume enclosed by the section (on the side away from the wall) and the area of the section, since the momentum injected in that volume must leave through the section: $h-y$ for the channel, $\pi r^2/(2\pi r)=r/2$ for the pipe. This geometric statement will reappear in Sec.~\ref{sec:renewal} as a statement about residence times.

Integrating the steady form of Eq.~\eqref{eq:balance} over the whole cross-section gives the force balance for any duct,
\begin{equation}
u_\tau^2 \equiv \frac{\overline{\tau}_w}{\rho} = G\,\Rh, \qquad \Rh = \frac{A_c}{P},
\label{eq:utau}
\end{equation}
where $\overline{\tau}_w$ is the perimeter-averaged wall shear stress and $\Rh$ the hydraulic radius ($\Rh=h$ for the channel and $\Rh=R/2$ for the pipe). With the bulk velocity $\Ub = A_c^{-1}\int_{\mathcal{A}}U\,\dd A$, we use the skin-friction coefficient and the Darcy friction factor
\begin{equation}
C_f = \frac{2u_\tau^2}{\Ub^2}, \qquad f = \frac{8u_\tau^2}{\Ub^2}=4C_f,
\label{eq:Cf}
\end{equation}
and the bulk Reynolds numbers $Re_b=2h\Ub/\nu$ (channel) and $Re_D=2R\Ub/\nu$ (pipe); the friction Reynolds number is $Re_\tau=u_\tau h/\nu$ or $u_\tau R/\nu$. Wall units are denoted by a superscript plus, $y^+=y\,u_\tau/\nu$ and $U^+=U/u_\tau$.

Multiplying the streamwise momentum equation by $u$ and averaging over the whole flow shows that the power injected by the pressure gradient balances the total dissipation rate,
\begin{equation}
G\,\Ub = \bar\varepsilon_{\rm tot} = \nu\langle|\nabla U|^2\rangle + \langle\varepsilon'\rangle,
\label{eq:energy}
\end{equation}
where angle brackets denote the average over the cross-section and $\varepsilon'$ is the turbulent dissipation; transport terms integrate to zero.

Equations~\eqref{eq:balance}--\eqref{eq:energy} are exact but not closed: the turbulent part of $\bm{J}$ requires a model. Section~\ref{sec:identities} reformulates it in terms of the statistics of the carriers of momentum.

\section{The mean velocity as an age}
\label{sec:identities}
\label{sec:carriers}

\begin{figure*}[t]
\centering
\includegraphics[width=\textwidth]{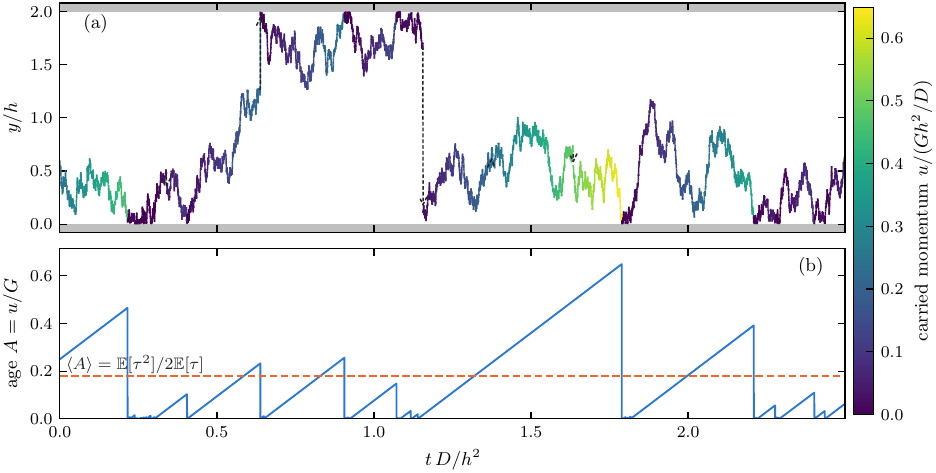}
\caption{Age of a carrier and the momentum it carries under (H1)--(H3). (a) Cross-stream position $y(t)$ of a carrier in a channel of half-width $h$ performing Brownian motion with diffusivity $D$ and occasional uniform relocations (dashed arrows), colored by the streamwise momentum it carries; the carrier is reflected at the walls ($y=0$ and $y=2h$, gray) but loses its momentum there. (b) The age $A$, i.e., the time since the last wall contact, and hence the momentum held, $GA$, grows linearly between wall contacts and is reset at each contact. The time average of the sawtooth (dashed) is $\E[\tau^2]/2\E[\tau]$, where $\tau$ is the duration of the excursions between wall contacts [Eq.~\eqref{eq:inspection}].}
\label{fig:sketch}
\end{figure*}

Equation~\eqref{eq:balance} is a conservation law with a uniform source and absorbing walls. It can be read as the balance of a population: the mean streamwise momentum per unit mass, $U$, is the density of \emph{units of momentum}, i.e., of momentum counted in small, identical amounts, which are injected uniformly at the rate $G$, carried across the section by the current $\bm{J}$, and removed when they reach a wall. In probabilistic terms, it is the forward equation of particles injected uniformly, transported by a molecular and a turbulent current, and killed at their first wall contact.

We describe the carriers of these units by a stochastic process $\bm{Y}(t)$ in the cross-section, with three assumptions. (H1) The carriers have uniform density, a version of Thomson's well-mixed condition~\cite{Thomson1987}, so that there is no net cross-stream flux of carriers through any surface. (H2) At every wall contact a carrier resets its momentum to zero (equivalently, it is absorbed and replaced at the same point by a new carrier with zero momentum): this is the no-slip condition. (H3) Each carrier gains streamwise momentum at the constant rate $G$ from the pressure gradient, so that a carrier of age $A$, the time since its last wall contact, holds the momentum $G\,A$ per unit mass (Fig.~\ref{fig:sketch}). Counting the momentum held by the carriers found at $\bm{y}$ then gives, in the steady state,
\begin{equation}
U(\bm{y}) = G\,\bar a(\bm{y}), \qquad \bar a(\bm{y})=\E[A\,|\,\bm{Y}=\bm{y}]:
\label{eq:Uage}
\end{equation}
\emph{the mean velocity is the pressure gradient times the mean age of the carriers}. Looking forward in time instead, each unit is removed at the next wall contact of its carrier, so that its remaining lifetime is the \emph{residual time} of the carrier, a first-passage time. The units are absorbed at the wall, which gives the population balance and the first-passage problem; the carriers are renewed there, which gives the age.

Dividing the steady form of Eq.~\eqref{eq:balance} by $G$ gives the balance of the mean age,
\begin{equation}
\nabla_\perp\cdot\bm{J}_a = 1, \qquad \bm{J}_a=\frac{\bm{J}}{G}, \qquad \bar a = 0 \ \text{at the walls}:
\label{eq:agebalance}
\end{equation}
age is produced at unit rate everywhere and removed at the walls by the age current $\bm{J}_a$. Reversing time gives the same balance, $\nabla_\perp\cdot\bm{J}_T = 1$ with $T=0$ at the walls, for the mean residual time $T$.

Because the carriers have uniform density, as many of them cross a surface toward the wall as away from it; the net current arises because those crossing toward the wall have been away from it longer, and hold more momentum, than those crossing away from it. In the channel, integrating from the centerline,
\begin{equation}
\frac{J}{G} = -\nu\,\frac{\dd\bar a}{\dd y} - n\,\big(\bar A_{\downarrow}-\bar A_{\uparrow}\big) = -(h-y),
\label{eq:agecurrent}
\end{equation}
and $-r/2$ in the pipe, where $n(y)$ is the rate, per unit area, at which carriers cross the level $y$ in each direction by their turbulent motion, and $\bar A_{\downarrow}$ and $\bar A_{\uparrow}$ are the mean ages of the carriers crossing toward and away from the wall. The viscous stress is $G$ times the molecular age current, and the Reynolds stress, $-\overline{u'v'}=G\,n(\bar A_{\downarrow}-\bar A_{\uparrow})$, is $G$ times the net age carried by the crossings.

When $\bm{Y}(t)$, possibly augmented by internal variables such as a velocity, is a Markov process with generator $\Lop$, the two balances close into~\cite{Gardiner2009,Redner2001}
\begin{equation}
\Lop\, T = -1, \qquad \Lop^\dagger \bar a = -1,
\label{eq:backward}
\end{equation}
with $T=0$ for carriers arriving at the wall and $\bar a=0$ for carriers leaving it: the backward equation for the mean first-passage time and its adjoint, $\Lop^\dagger$ being the generator of the time-reversed carriers~\cite{HaussmannPardoux1986,Porporato2011}. If the motion is \emph{time-reversible}, $\Lop^\dagger=\Lop$, the age and residual-time distributions at a given position coincide, and
\begin{equation}
U(\bm{y}) = G\,T(\bm{y}).
\label{eq:UGT}
\end{equation}

\section{Residence times, bulk velocity and friction}
\label{sec:renewal}
\label{sec:little}

Per unit length of duct, the momentum contained in the cross-section is $\Ub A_c$, and the momentum injected per unit time, equal in the steady state to that removed at the walls, is $G A_c$. Their ratio, $\Ub/G$, is therefore the mean residence time of momentum in the duct. In the carrier picture each unit lives for the residual time of its carrier, and Little's law~\cite{Little1961} states that
\begin{equation}
\Ub = G\,\langle T\rangle_{\rm inj},
\label{eq:little}
\end{equation}
with $\langle T\rangle_{\rm inj}$ the mean first-passage time to the walls averaged over the stationary state: whatever the carriers are, their mean first-passage time must equal the residence time of momentum. Equation~\eqref{eq:little} holds for any stationary process, and is equivalent to the result of Reimann, Schmid and H\"anggi that Kramers' flux-over-population rate equals the inverse mean first-passage time~\cite{ReimannSchmidHanggi1999,Kramers1940,HanggiTalknerBorkovec1990}, here with flux $G A_c$ and population $\Ub A_c$. The bulk velocity, and hence the friction coefficient $C_f=2\Rh/(G\langle T\rangle_{\rm inj}^2)$, is thus a mean first-passage time.

The friction coefficient depends only on the mean and the variance of the time between successive wall contacts. Between two contacts a carrier makes an excursion of duration $\tau$, during which its age grows from $0$ to $\tau$; the time-averaged age is therefore
\begin{equation}
\langle A\rangle = \frac{\E[\tau^2]}{2\,\E[\tau]} = \frac{\E[\tau]}{2}\left(1+\CV_\tau^2\right),
\label{eq:inspection}
\end{equation}
where $\CV_\tau$ is the coefficient of variation of $\tau$. This is the inspection paradox of renewal theory~\cite{CalabresePorporato2015,Bjorkstrom1978}: a carrier observed at a random time is more likely to be in a long excursion, so that long excursions raise the bulk velocity more than in proportion to their duration. With $\E[\tau]=\Rh/f_w$ from Kac's lemma~\cite{Kac1947}, where $f_w$ is the rate of wall contacts per unit wall area, $\Ub=G\langle A\rangle$ and Eq.~\eqref{eq:utau} give
\begin{equation}
C_f = \frac{8\,(f_w/u_\tau)^2}{\left(1+\CV_\tau^2\right)^2}:
\label{eq:Cfrenewal}
\end{equation}
friction increases with the frequency of wall contacts and decreases with the irregularity of the excursions.

The same counting gives the shear stress. Let $\Omega$ be a core region of volume $V_{\rm in}$, bounded by a surface of area $S$ and containing no wall, and let $n$ be the rate, per unit area, at which carriers enter it. Over a long time $\mathcal{T}$ the carriers, one per unit volume, spend in $\Omega$ a total time $V_{\rm in}\mathcal{T}$, which is also the number of visits, $nS\mathcal{T}$, times their mean duration $\E[\theta]$; this is Kac's lemma in the form $n\,\E[\theta]=V_{\rm in}/S$~\cite{Kac1947,Benichou2005}. Since there are no walls in $\Omega$, a carrier ages by exactly $\theta$ during a visit, so that
\begin{equation}
n\,\big(\bar A_{\rm out}-\bar A_{\rm in}\big) = \frac{V_{\rm in}}{S}.
\label{eq:crossing}
\end{equation}
Multiplied by $G$, the left-hand side is the total shear stress at the surface, and the right-hand side is the geometric factor of Sec.~\ref{sec:balance}, $(h-y)$ for the channel and $r/2$ for the pipe. For differentiable paths the crossing and wall-contact rates follow from one-time statistics (Rice's formula~\cite{Rice1944}), whereas $\CV_\tau$ is a two-time property: single-point statistics cannot determine the friction. Nor do these identities fix the shape of the profile, which depends on the geometry of the paths and on their time-reversal properties. 
\section{Viscosity and the no-slip condition}
\label{sec:noslip}

The wall must be \emph{reachable}, so that carriers actually touch it, and it must be \emph{fully absorbing}, so that touching it resets the momentum. Writing the total stress as $K\,U'$, with $K=\nu+\nu_t$ and a general eddy viscosity $\nu_t=-\overline{u'v'}/U'$, the mean momentum balance $K\,U'=G(h-y)$ integrates to
\begin{equation}
U(y) = U(0) + G\int_0^y\frac{h-y'}{K(y')}\,\dd y',
\label{eq:Uint}
\end{equation}
which is exact for any flow, with $U(0)$ fixed by what happens to the carriers at the wall. The integral converges at the wall, so that the velocity has a finite wall value, if and only if
\begin{equation}
\int_0\frac{\dd y}{K(y)} < \infty ,
\label{eq:feller}
\end{equation}
which is precisely Feller's condition for the wall to be reachable in finite time by carriers diffusing with diffusivity $K$ and uniform invariant measure (H1)~\cite{Feller1952}.
If $K\sim y^m$ near the wall, the wall is reachable for $m<1$ and unreachable for $m\geq1$. Turbulent motions alone cannot reach a smooth wall: no-slip and no-penetration imply $u'\sim y$, $v'\sim y^2$ and $\overline{u'v'}\sim y^3$, so that the turbulent diffusivity vanishes as $K_t\sim y^3$, and even Prandtl's mixing-length diffusivity $K_t=\kappa u_\tau y$ gives a logarithmically divergent profile with no wall value. Momentum can be delivered to a smooth wall only by molecular diffusion ($m=0$), at every Reynolds number. The viscous sublayer is the region where this bottleneck operates, and the additive constant of the logarithmic law reflects how efficiently the outer motion feeds carriers to it. For Lagrangian particles of the flow, the same conclusion follows from the fact that $\dd y/\dd t=v\sim y^2$: an advected particle needs an infinite time to reach the wall, and in the exact Lagrangian representation of the flow it is the noisy trajectories that reach it (Appendix~\ref{app:particles})~\cite{DrivasEyink2017,EyinkGuptaZaki2020a}.

\section{Stochastic closures}
\label{sec:models}

\subsection{Brownian motion: laminar flow}
\label{sec:laminar}

In laminar flow the carriers are the fluid particles, whose cross-stream motion is Brownian with diffusivity $\nu$ (Appendix~\ref{app:particles}). With $\Lop=\nu\nabla_\perp^2$, Eq.~\eqref{eq:backward} becomes
\begin{equation}
\nu\nabla_\perp^2T = -1 \ \text{in } \mathcal{A}, \qquad T=0 \ \text{on the walls},
\label{eq:laminar}
\end{equation}
which with $U=G\,T$ is the Poiseuille problem for an arbitrary cross-section. For the channel and the pipe,
\begin{equation}
U = \frac{G}{2\nu}\,y\,(2h-y), \qquad U = \frac{G}{4\nu}\,(R^2-r^2):
\label{eq:poiseuille}
\end{equation}
the Poiseuille paraboloid is the pressure gradient times the mean time that a random walker with diffusivity $\nu$, started at $y$, needs to reach a wall.

Little's law~\eqref{eq:little} gives the friction factor of any duct in terms of the mean exit time:
\begin{equation}
f\,Re_{D_h} = \frac{32\,\Rh^2}{\nu\,\langle T\rangle},
\label{eq:poiseuillenumber}
\end{equation}
with $D_h=4\Rh$ the hydraulic diameter. The Poiseuille number is $32$ times the ratio of the diffusive time $\Rh^2/\nu$ to the mean exit time; with $\langle T\rangle=h^2/3\nu$ and $R^2/8\nu$ one recovers $f\,Re_{D_h}=96$ for the channel and $f\,Re_D=64$ for the pipe.

\subsection{Jump--diffusions: general formulation}
\label{sec:jumpgeneral}

Turbulent cross-stream transport is carried by events of finite size, including ejections and sweeps, rather than by an accumulation of infinitesimal steps. The simplest stochastic description that retains this feature is a jump--diffusion~\cite{DalyPorporato2006}: carriers diffuse with the molecular viscosity $\nu$ and, in addition, jump from $y$ to $y'$ with a rate density $W(y,y')$. We write
\begin{equation}
W(y,y') = \lambda(y)\,\phi(y'\,|\,y), \qquad \lambda(y)=\int W(y,y')\,\dd y',
\label{eq:Wgeneral}
\end{equation}
where $\lambda(y)$ is the total jump frequency at $y$ and $\phi(y'|y)$ the landing distribution, i.e., the distribution of the jump $\xi=y'-y$ given the departure point. The generator of the cross-stream motion is
\begin{equation}
\Lop f(y) = \nu f''(y) + \int W(y,y')\left[f(y')-f(y)\right]\dd y',
\label{eq:jumpgenerator}
\end{equation}
and the carrier density $p(y,t)$ obeys the master (Kolmogorov--Feller) equation~\cite{Gardiner2009,Laio2001,DalyPorporato2006}
\begin{equation}
\frac{\partial p}{\partial t} = \nu\,\frac{\partial^2 p}{\partial y^2} - \lambda(y)\,p(y,t) + \int \lambda(y')\,\phi(y\,|\,y')\,p(y',t)\,\dd y' :
\label{eq:master}
\end{equation}
carriers diffuse, leave $y$ at the rate $\lambda(y)$, and arrive at $y$ from every other point $y'$ at the rate $\lambda(y')\phi(y|y')$. Two classes of landing distributions are useful. If $\phi(y'|y)=\psi(y'-y)$ the jumps are additive, with lengths independent of position; if $\phi(y'|y)=y^{-1}g(y'/y)$ they are multiplicative, with lengths proportional to the distance from the wall, and the process is translation invariant in $\ln y$; this is the natural class for wall turbulence (Sec.~\ref{sec:hierarchy}). It is also convenient to separate the jumps toward the wall ($y'<y$, sweeps) from those away from it ($y'>y$, ejections), $\lambda\phi=\lambda_\downarrow\phi_\downarrow+\lambda_\uparrow\phi_\uparrow$, each family with its own frequency and normalized landing distribution. Condition (H1), i.e., the uniform density $p=1$, holds if and only if the gain term in Eq.~\eqref{eq:master} balances the loss,
\begin{equation}
\int \lambda(y')\,\phi(y\,|\,y')\,\dd y' = \int W(y',y)\,\dd y' = \lambda(y):
\label{eq:Wbalance}
\end{equation}
the rate of arrivals at $y$ equals the rate of departures from $y$, and the kernel must be doubly stochastic. Position-dependent rates and jump lengths are allowed, but they must be compensated by the landing distribution, the jump counterpart of Thomson's well-mixed condition~\cite{Thomson1987} and of the noise-induced drifts of state-dependent jump processes~\cite{BartlettPorporato2018}. Time reversal replaces $W(y,y')$ with $W(y',y)$, so the motion is reversible if and only if $W$ is symmetric. In that case $U=G\,T$ with
\begin{equation}
\nu T'' + \int W(y,y')\left[T(y')-T(y)\right]\dd y' = -1,
\label{eq:jdbackward}
\end{equation}
and for a nonsymmetric kernel the mean age obeys the same equation with $W(y',y)$ in place of $W(y,y')$ [Eq.~\eqref{eq:backward}].

Integrating Eq.~\eqref{eq:jdbackward} with symmetric $W$ from the wall to $y$ gives the total-stress balance $\nu U'+F_J=G(h-y)$, with the momentum flux carried by the jumps across level $y$
\begin{equation}
F_J(y) = \int_0^y\!\dd y_1\!\int_y^{h}\!\dd y_2\,W(y_1,y_2)\left[U(y_2)-U(y_1)\right],
\label{eq:jumpfluxgeneral}
\end{equation}
which is $G$ times the age difference carried by the crossing jumps; the one-way rate of jumps across $y$ is $n_J(y)=\int_0^y\dd y_1\int_y^h\dd y_2\,W(y_1,y_2)$, in agreement with the crossing identity~\eqref{eq:crossing}.

If $U$ varies little over a jump, expanding $U(y')$ about $y$ in Eq.~\eqref{eq:jdbackward} and using Eq.~\eqref{eq:Wbalance}, which gives $M_1=\tfrac12M_2'$ to leading order for the jump moments $M_k(y)=\int(y'-y)^kW(y,y')\,\dd y'$, yields
\begin{equation}
\left[(\nu+K_J)\,U'\right]' = -G, \qquad K_J(y)=\tfrac12 M_2(y)=\tfrac12\lambda\,\langle\xi^2\rangle ,
\label{eq:KMapprox}
\end{equation}
an eddy-viscosity equation with Taylor's diffusivity: half the jump frequency times the mean-square jump~\cite{Taylor1921}. Mixing-length and eddy-viscosity closures can thus be seen as the second-order (Kramers--Moyal) truncation of a jump process.

\subsection{Uniform relocation: surface renewal}
\label{sec:reloc}

\begin{figure*}[t]
\centering
\includegraphics[width=\textwidth]{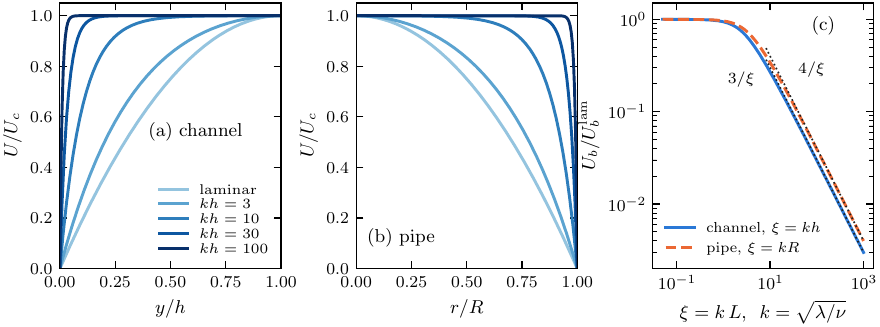}
\caption{Diffusion with uniform relocation at rate $\lambda$ (surface renewal), Eqs.~\eqref{eq:reloc_channel}--\eqref{eq:reloc_pipe}. (a) Channel and (b) pipe profiles, normalized by the centerline velocity, for increasing $kh$ or $kR$, with $k=\sqrt{\lambda/\nu}$; the laminar profiles correspond to $k=0$. (c) Bulk velocity normalized by its laminar value versus $\xi=kh$ (channel) or $\xi=kR$ (pipe); dotted lines are the asymptotes~\eqref{eq:relocUb}.}
\label{fig:reloc}
\end{figure*}

Consider first carriers diffusing with diffusivity $\nu$ and jumping at rate $\lambda$ to a point chosen uniformly in the cross-section, $W=\lambda/|\mathcal A|$ in Eq.~\eqref{eq:Wgeneral}. The jumps preserve the uniform measure and are reversible. This representation of momentum exchange by large eddies that sweep fluid from the core to the wall and back is the picture behind the surface-renewal theory of Danckwerts~\cite{Danckwerts1951} and the Einstein--Li model of the viscous sublayer~\cite{EinsteinLi1956}. The backward equation~\eqref{eq:jdbackward} becomes
\begin{equation}
\nu\nabla_\perp^2T + \lambda\left(\langle T\rangle - T\right) = -1,
\label{eq:relocbackward}
\end{equation}
where $\langle T\rangle$ is the cross-sectional average, to be determined self-consistently. With $k=\sqrt{\lambda/\nu}$, the solution is proportional to $1+\lambda\langle T\rangle$, and averaging it fixes this constant, which gives
\begin{align}
U &= \frac{G}{\lambda}\,kh\coth(kh)\left[1-\frac{\cosh k(y-h)}{\cosh kh}\right],
\label{eq:reloc_channel}\\
U &= \frac{G}{\lambda}\,\frac{kR\,I_0(kR)}{2\,I_1(kR)}\left[1-\frac{I_0(kr)}{I_0(kR)}\right],
\label{eq:reloc_pipe}
\end{align}
for the channel and the pipe, where $I_0$ and $I_1$ are modified Bessel functions; the bulk velocities are $\Ub=(G/\lambda)[kh\coth(kh)-1]$ and $\Ub=(G/\lambda)[kRI_0(kR)/2I_1(kR)-1]$. Both reduce to Eq.~\eqref{eq:poiseuille} as $\lambda\to0$ and satisfy $\nu U'=u_\tau^2$ at the wall exactly. For $k\Rh\gg1$ the profile has a flat core and a wall layer of thickness $\delta=\sqrt{\nu/\lambda}$, and in both geometries
\begin{equation}
\Ub \simeq \frac{u_\tau^2}{\sqrt{\lambda\nu}}
\label{eq:relocUb}
\end{equation}
[Fig.~\ref{fig:reloc}(c)]. The friction law depends on which clock sets $\lambda$. If the relocations are produced by outer eddies, $\lambda=\alpha\, u_\tau/\Rh$, then $\Ub/u_\tau=(u_\tau\Rh/\alpha\nu)^{1/2}$ and $C_f=2\alpha^{2/3}(\Ub\Rh/\nu)^{-2/3}$, a law intermediate between the laminar and the turbulent ones. If instead $\lambda$ is set by the near-wall bursting period, $\lambda=u_\tau^2/(\nu T^+)$ with $T^+\approx 100$, the wall layer has thickness $\delta^+=\sqrt{T^+}\approx10$---a viscous sublayer---and $\Ub^+\to\sqrt{T^+}$ becomes independent of the Reynolds number. A single relocation scale, whatever its clock, cannot produce the logarithmic law.

\subsection{Log-law from wall-attached relocations}
\label{sec:hierarchy}

Townsend's attached-eddy hypothesis~\cite{Townsend1976,MarusicMonty2019} suggests a hierarchy of relocations. We assume that the eddies of size $s$ are attached to the wall, with a number density per unit size and a turnover rate both inversely proportional to $s$, so that eddies of size between $s$ and $s+\dd s$ occur at the rate $\kappa\,u_\tau\,s^{-2}\,\dd s$, with $\kappa$ a dimensionless constant that will turn out to be the von K\'arm\'an constant. An eddy of size $s$ relocates carriers uniformly within its own layer $0<y<s$. This self-similar hierarchy gives the logarithmic law; it will then be modified at its two ends, near the wall, where no-penetration suppresses the jumps, and near the centerline, where no eddies are larger than $h$.

\emph{Jump frequency, sweeps and ejections.} A carrier at $y$ is moved by all eddies with $s>y$, so that its jump frequency is
\begin{equation}
\lambda(y) = \int_y^h \frac{\kappa u_\tau}{s^2}\,\dd s = \kappa u_\tau\left(\frac1y-\frac1h\right),
\label{eq:lambda}
\end{equation}
the turnover rate of the eddies of size $y$. Because the carrier is moved only by the eddies larger than its own height, the sizes of these eddies are themselves scale free: their probability density is $y/s^2$ for $y<s\ll h$, i.e., $P(S>s)=y/s$. An eddy of size $s$ moves the carrier toward the wall (a sweep) with probability $y/s$ and away from it (an ejection) with probability $1-y/s$. Summing over the eddies, for $y\ll h$ the two families of Sec.~\ref{sec:jumpgeneral} are equally frequent, $\lambda_\downarrow=\lambda_\uparrow=\kappa u_\tau/2y$, with landing distributions
\begin{equation}
\phi_\downarrow(y'|y)=\frac{1}{y}\ \ (y'<y), \qquad \phi_\uparrow(y'|y)=\frac{y}{y'^2}\ \ (y<y'\ll h).
\label{eq:sweepejection}
\end{equation}
The two families differ in how they depend on the size of the eddy. A sweep lands uniformly in $(0,y)$ whatever the size of the eddy that produced it: it forgets $s$, it is bounded by the wall, and its mean length is $y/2$. An ejection lands uniformly in $(y,s)$ and thus inherits the scale-free distribution of $s$: $\phi_\uparrow$ has a Pareto tail with exponent one, $P(Y'>y')=y/y'$. Its mean length, $\approx y\ln(h/y)$, and its mean square, $\approx yh$, grow with the size of the channel. The exponent one reflects the three factors $1/s$ of the hierarchy---number density, turnover rate and uniform landing---and is the marginal case in which the mean length of the ejections diverges logarithmically.

Both families are multiplicative: with $\mathcal{U}$ uniform in $(0,1)$, a sweep takes $y$ to $\mathcal{U}y$ and an ejection to $y/\mathcal{U}$. In the variable $\zeta=\ln y$ the jumps are therefore additive, with the two-sided exponential (Laplace) distribution $\tfrac12 e^{-|\Delta\zeta|}$, independent of the departure point, and occur at the rate $\kappa u_\tau e^{-\zeta}$. In the inner region a carrier thus performs a symmetric random walk in $\ln y$ with unit step scale and a clock that runs faster near the wall in proportion to $1/y$. The asymmetry between sweeps and ejections appears when returning to physical distance, $y'=y\,e^{\pm E}$ with $E$ exponential: $e^{-E}$ is uniform in $(0,1)$, while $e^{E}$ is Pareto. The heavy tail is then truncated at $y'\approx h$ by the absence of larger eddies, $\phi_\uparrow\propto y'^{-2}-h^{-2}$, so that its range, $\ln(h/y)$, grows with the Reynolds number. In the model, sweeps and ejections are thus equally frequent at every height, but sweeps are bounded by the wall, while ejections are heavy-tailed.

Combining the two families, $W=\lambda_\downarrow\phi_\downarrow+\lambda_\uparrow\phi_\uparrow$, or directly summing the relocations of the eddies larger than both $y$ and $y'$, gives the kernel
\begin{equation}
W(y,y') = \int_{\max(y,y')}^h\frac{\kappa u_\tau}{s^3}\,\dd s = \frac{\kappa u_\tau}{2}\left[\frac{1}{\max(y,y')^2}-\frac{1}{h^2}\right]
\label{eq:kernel}
\end{equation}
for jumps between $y$ and $y'$ in a half-channel.

\emph{Logarithmic law.} In the inner region, insert $U=A\,u_\tau\ln y + B'$ into the momentum flux carried by the jumps across level $y$,
\begin{equation}
-\overline{u'v'}(y) = \int_0^y\!\dd y_1\!\int_y^{h}\!\dd y_2\,W(y_1,y_2)\left[U(y_2)-U(y_1)\right].
\label{eq:jumpflux}
\end{equation}
With $y_1=a\,y$ and $y_2=b\,y$ the Jacobian cancels the factor $y^{-2}$ of the kernel, and for $y\ll h$ the flux becomes independent of $y$,
\begin{equation}
-\overline{u'v'} = \frac{\kappa A u_\tau^2}{2}\int_0^1\!\dd a\int_1^\infty\!\dd b\,\frac{\ln(b/a)}{b^2} = \kappa A\,u_\tau^2,
\label{eq:jumpstress}
\end{equation}
since the double integral equals $\int_1^\infty b^{-2}\ln b\,\dd b-\int_0^1\ln a\,\dd a=2$. The constant-stress condition $-\overline{u'v'}=u_\tau^2$ is satisfied if and only if $A=1/\kappa$, i.e.,
\begin{equation}
U=\frac{u_\tau}{\kappa}\,\ln y+B'.
\label{eq:kappa}
\end{equation}
The logarithmic law is therefore an exact property of a self-similar hierarchy of relocations, and the von K\'arm\'an constant is its rate coefficient. Three further consequences are worth noting. First, in the logarithmic region $\lambda=\kappa u_\tau/y$ and the effective eddy viscosity is $K=\kappa u_\tau y=\lambda\,y^2$: the effective jump length is $y$, although the second moment of the jump lengths diverges with $h$---the transport is nonlocal and nonetheless gradient-like. Second, the rate at which jumps cross level $y$ in each direction is uniform, $n=\kappa u_\tau/2$, so that by Eq.~\eqref{eq:crossing} each crossing carries on average a momentum difference $2u_\tau/\kappa\approx5u_\tau$: momentum is transported by relatively few, strong events. Third, because of the Pareto tail of the ejections, the kernel~\eqref{eq:kernel} decays as $|y-y'|^{-2}$ for $y'\gg y$, the tail of a Cauchy flight (stable index one); it provides a physical, rather than fitted, nonlocal operator to compare with the fractional models of wall turbulence~\cite{SongKarniadakis2018,SongKarniadakis2021} and with directly measured eddy-viscosity kernels~\cite{ParkMani2024}.

\emph{Core and wall corrections.} We now add the two corrections anticipated above. Near the centerline the hierarchy switches off, since $\lambda\to0$ as $y\to h$; we add the largest eddy explicitly as a uniform relocation over the half-channel at rate $\alpha u_\tau/h$, i.e., a term $\alpha u_\tau/h^2$ in $W$, which is the relocation model of Sec.~\ref{sec:reloc} acting at the outer scale. Near the wall, the jumps must vanish because of no-penetration; we multiply $W$ by the symmetric factor $[1-\exp(-\min(y,y')/y_v)]^2$, which blocks the sweeps that would land within a few wall units of the wall and preserves the uniform measure. Momentum then reaches the wall by viscous diffusion, as required by Sec.~\ref{sec:noslip}. The mean profile solves
\begin{equation}
\nu U'' + \int_0^h W(y,y')\left[U(y')-U(y)\right]\dd y' = -G,
\label{eq:hierarchyeq}
\end{equation}
with $U(0)=0$ and $U'(h)=0$; for the pipe the same construction is carried out with the relocations uniform in area within annuli of thickness $s$ (Appendix~\ref{app:numerics}). The model thus contains three constants, $\kappa$, $\alpha$ and $y_v^+$, with clear roles: $\kappa$ sets the logarithmic slope, $\alpha$ the strength of the wake, and $y_v^+$ the additive constant of the logarithmic law, i.e., the efficiency with which the near-wall layer delivers momentum to the wall (Sec.~\ref{sec:noslip}).

\begin{figure*}[t]
\centering
\includegraphics[width=\textwidth]{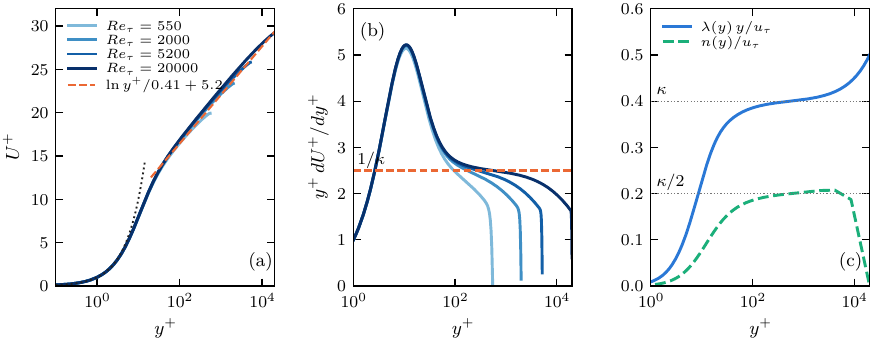}
\caption{Hierarchy of wall-attached relocations combined with viscous diffusion, Eq.~\eqref{eq:hierarchyeq}, in a channel ($\kappa=0.4$, $\alpha=0.5$, $y_v^+=5$). (a) Mean profiles for four Reynolds numbers; dashed: standard logarithmic law, $U^+=\ln y^+/0.41+5.2$; dotted: $U^+=y^+$. (b) Indicator function, which approaches the plateau $1/\kappa$ predicted by Eq.~\eqref{eq:kappa}. (c) Jump frequency times wall distance, $\lambda y/u_\tau$, and one-way crossing rate $n/u_\tau$ at $Re_\tau=2\times10^4$; both approach the values $\kappa$ and $\kappa/2$ of the logarithmic region and vanish at the wall because of the blocking factor.}
\label{fig:hierarchy}
\end{figure*}

\begin{figure*}[t]
\centering
\includegraphics[width=\textwidth]{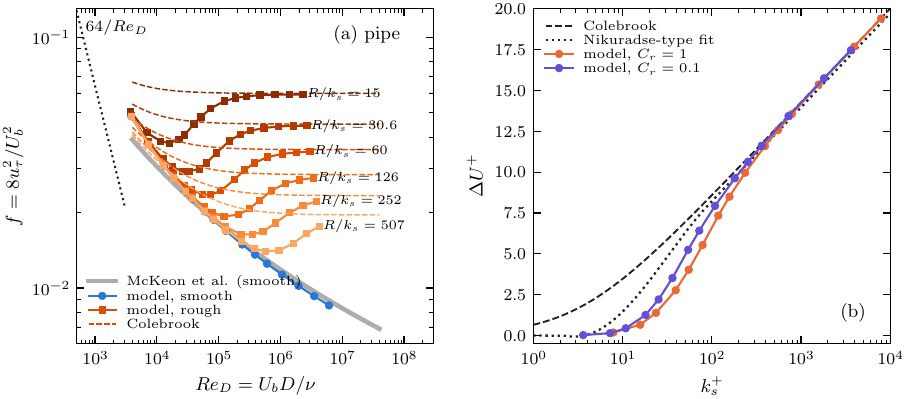}
\caption{Smooth and rough walls. (a) Pipe friction factors: laminar law $64/Re_D$ (dotted), model for smooth walls (circles), Superpipe correlation~\cite{McKeonZagarolaSmits2005} (thick gray), model for rough walls with relative sand roughness $R/k_s$ (squares, Sec.~\ref{sec:rough}) and Colebrook's formula~\cite{Colebrook1939} for the same $k_s$ (dashed); model results at the lowest Reynolds numbers ignore transitional dynamics. (b) Roughness function versus equivalent sand-grain roughness for two roughness densities, compared with Colebrook's interpolation~\cite{Colebrook1939} (dashed) and a fit of Nikuradse's sand-grain data~\cite{CebeciBradshaw1977} (dotted).}
\label{fig:friction}
\end{figure*}

With $\kappa=0.4$, $\alpha=0.5$ and $y_v^+=5$, the same for channel and pipe, Eq.~\eqref{eq:hierarchyeq} gives the profiles of Fig.~\ref{fig:hierarchy}. The indicator function $y^+\,\dd U^+/\dd y^+$ approaches $1/\kappa$ as $Re_\tau$ increases, the additive constant is $B\approx5.3$--$5.5$, and the defect profiles collapse in outer units. The pipe friction factors are shown in Fig.~\ref{fig:friction}(a). For the pipe, the model is within about $3\%$ of the Superpipe correlation of McKeon \emph{et al.}~\cite{McKeonZagarolaSmits2005} for $800\le Re_\tau\le 1.2\times10^4$ and within $5\%$ up to $Re_\tau=10^5$; the slow drift reflects the slightly smaller von K\'arm\'an constant ($\kappa=0.40$ instead of $0.42$) implied by the correlation. For the channel, the model is within $3\%$ of Dean's power-law correlation~\cite{Dean1978} for $2\times10^4\lesssim Re_b\lesssim10^5$ and within $8\%$ up to $Re_b=2.5\times10^5$; at higher Reynolds numbers the model follows a logarithmic friction law, $\sqrt{2/C_f}\simeq\kappa^{-1}\ln Re_\tau+\mathrm{const}$, which a power law cannot follow. Below $Re_\tau\approx 400$ the model overpredicts the friction, as expected since it ignores the transitional dynamics.

\section{Rough walls: from boundary to volumetric absorption}
\label{sec:rough}

Over a rough wall, the streamwise momentum is removed not only by viscous stresses on the wall but also, and eventually predominantly, by the pressure drag on the roughness elements~\cite{Nikuradse1933,Jimenez2004,FlackSchultz2010,Chung2021}. In the exact decomposition~\eqref{eq:Uexact}, this form drag appears as a leading-order contribution to $\Pi$: around the elements the pressure gradient departs on average from its mean linear part, opposing the flow, so that $\eta$ no longer has zero mean at fixed points of the roughness layer. In the first-passage picture it has a simple meaning: units of momentum can now be destroyed \emph{in the volume}, before their carrier reaches the wall.

We represent the roughness by a layer of height $k$ in which the mean drag force per unit mass is $\frac12 C_d\,a\,|U|U$, with $a$ the frontal area of the elements per unit volume and $C_d$ a drag coefficient~\cite{Raupach1996,Poggi2004}. A unit of momentum held by a carrier at $y<k$ is then destroyed at rate
\begin{equation}
\mu(y) = \frac{C_d\,a}{2}\,|U(y)| = \frac{C_r}{k}\,|U(y)|, \qquad C_r=\frac{C_d\,a\,k}{2},
\label{eq:killing}
\end{equation}
where the dimensionless roughness density $C_r$ measures the drag of the elements. The mean velocity becomes a survival-weighted age,
\begin{equation}
\begin{split}
U(\bm{y}) = G\,\E\Bigg[&\int_0^{A}\exp\!\left(-\int_{t-s}^{t}\mu\big(\bm{Y}(t')\big)\dd t'\right)\dd s\\
&\Big|\;\bm{Y}(t)=\bm{y}\Bigg],
\end{split}
\label{eq:FKkilling}
\end{equation}
which is the Feynman--Kac formula with killing; for Markov dynamics the backward equation acquires the term $-\mu T$. Little's law~\eqref{eq:little} still holds, $\Ub=G\langle\ell\rangle$, with $\ell$ the lifetime of the units, and the force balance~\eqref{eq:utau} splits into a viscous and a form-drag part,
\begin{equation}
u_\tau^2 = G\,\Rh = \underbrace{\nu\,\overline{\partial_n U}\big|_w}_{\text{wall contacts}} + \underbrace{\frac{1}{P}\int_{\mathcal{A}}\mu\,U\,\dd A}_{\text{volumetric absorption}}.
\label{eq:split}
\end{equation}
Because $\mu$ depends on $U$, Eq.~\eqref{eq:FKkilling} is a nonlinear self-consistency condition; the units are killed at a rate set by the mean flow they themselves constitute. When the roughness protrudes well above the viscous layer, most units are destroyed in the volume of the roughness layer before their carriers ever reach the wall. The accessibility condition~\eqref{eq:feller} is no longer needed, viscosity drops out of the problem, $U/u_\tau$ depends only on $y/k$ and $y/\Rh$, and the friction factor becomes independent of the Reynolds number, as encoded in Strickler's scaling. 

We added the absorption~\eqref{eq:killing} to the hierarchy model of Sec.~\ref{sec:hierarchy}, without changing $\kappa$, $\alpha$ and $y_v^+$, and solved the resulting nonlinear equation by Newton iterations (Appendix~\ref{app:numerics}). The roughness depresses the velocity inside the roughness layer and shifts the logarithmic profile downward without changing its slope. The roughness function $\Delta U^+$, i.e., the downward shift of the logarithmic region, is shown in Fig.~\ref{fig:friction}(b) as a function of the equivalent sand-grain roughness $k_s^+$, defined by matching the fully rough asymptote $\Delta U^+=\kappa^{-1}\ln k_s^++B-8.5$; this gives $k_s/k=7.9$ for $C_r=1$ and $3.6$ for $C_r=0.1$. The flow is hydraulically smooth ($\Delta U^+<0.5$) for $k_s^+\lesssim10$, becomes fully rough for $k_s^+\gtrsim500$, and in between follows an inflectional curve closer to Nikuradse's sand-grain data than to the monotonic Colebrook interpolation~\cite{Colebrook1939}, with a shape that depends on the roughness density, as is observed for different roughness types~\cite{Jimenez2004,Chung2021}. The share of the wall stress taken by form drag grows from zero to about $90\%$ across the transition.

Figure~\ref{fig:friction}(a) shows the resulting friction factors for pipes with the relative roughness of Nikuradse's experiments. The model reproduces the characteristic shape of Nikuradse's curves: the friction factor first follows the smooth-wall law, then departs from it, passes through a minimum and rises to a Reynolds-number-independent plateau. In the present picture the dip has a simple origin: when the roughness elements first emerge from the viscous layer, they add a volumetric absorption channel whose efficiency grows with $k^+$, while the viscous channel is still active; the explanation is complementary to the spectral one of Gioia and Chakraborty~\cite{GioiaChakraborty2006}. At the highest Reynolds number computed ($Re_\tau=10^5$) the friction factors are within $2\%$ of Colebrook's fully rough values for $R/k_s\le60$, and within $10\%$ for $R/k_s=507$, which has not yet reached its plateau: the model approaches the fully rough regime more slowly than Nikuradse's data, which reach it at $k_s^+\approx70$. This is expected, since here roughness only absorbs momentum and does not enhance mixing; eddies shed by the elements could be represented by an additional relocation at the roughness scale, with rate of order $U(k)/k$. The first-passage framework is agnostic as to the functional form of the profile above the roughness: here it is logarithmic because it is inherited from the hierarchy of Sec.~\ref{sec:hierarchy}, but incomplete-similarity (power-law) descriptions of Nikuradse's profiles~\cite{PorporatoSordo2001} would correspond to different path geometries in the overlap region.

\section{Conclusions}
\label{sec:discussion}

Reading the mean velocity as the age of momentum yields residence-time identities for the stress, the bulk velocity and the friction coefficient that hold for any cross-stream motion, and links the shape of the profile to the geometry of the paths and to their time-reversal properties. The no-slip condition becomes a statement about first passage, and the von K\'arm\'an constant the rate coefficient of a self-similar hierarchy of relocations, in which carriers perform a symmetric random walk in $\ln y$, with sweeps bounded by the wall and heavy-tailed ejections.

Integrating noisy trajectories backward in time in DNS~\cite{EyinkGuptaZaki2020a,EyinkGuptaZaki2020b,DrivasEyink2017} would give the age distributions, the excursion statistics entering Eq.~\eqref{eq:Cfrenewal}, the crossing rates, the accommodation of individual sweeps and ejections, and the difference between age and first-passage profiles caused by the irreversibility of near-wall turbulence. The Reynolds stresses, unlike the mean profile, require two independent noisy trajectories in the same realization of the flow, a two-replica statistic related to spontaneous stochasticity~\cite{DrivasEyink2017}. The constants of the jump models remain to be derived, for instance by requiring that the agitation of the carriers be produced by the mean shear they create, through the pressure--strain transfer that also sets $\Pi$; the kernels can be compared directly with the eddy-viscosity operators measured in simulations~\cite{ManiPark2021,ParkMani2024}. Finally, the formulation extends beyond the flows studied here. A free surface reflects carriers without resetting their momentum; a moving wall injects momentum at the boundary rather than in the volume~\cite{Eyink2021}; for heat or mass transfer from walls at fixed temperature or concentration, the mean scalar is exactly the mean age of the fluid particles and the Nusselt number an inverse mean residence time; and landscapes eroded between fixed boundaries, which share logarithmic profiles and Moody-like diagrams~\cite{Porporato2022}, invite a first-passage reading of landscape evolution.

\appendix
\section{Physical carriers: fluid particles, scalars and pressure}
\label{app:particles}
\label{sec:particles}

In every realization the streamwise momentum equation,
\begin{equation}
\partial_t u + \bm{u}\cdot\nabla u = \nu\nabla^2 u + G + \eta, \qquad \eta = -\frac{1}{\rho}\frac{\partial p'}{\partial x},
\label{eq:NSx}
\end{equation}
with $u=0$ on the walls, is linear in $u$ once the flow is given: streamwise momentum behaves as a scalar produced at the rate $G+\eta$ and kept at zero on the walls. Its operator is that of \emph{noisy fluid particles},
\begin{equation}
\dd\bm{X}_t = \bm{u}(\bm{X}_t,t)\,\dd t + \sqrt{2\nu}\,\dd\bm{W}_t,
\label{eq:noisy}
\end{equation}
reflected at the walls, where the noise represents molecular diffusion, not turbulence. Since $\nabla\cdot\bm{u}=0$ in the fluid and $\bm{u}=0$ on the walls, their density remains exactly uniform. Advection alone cannot bring a particle to the wall in finite time~\cite{DrivasEyink2017}; the molecular noise is what lets particles touch it (Sec.~\ref{sec:noslip}). The mean age $a$ of the particles, i.e., the mean time since their last wall contact, and their mean residual time $T$, the mean time remaining before the next contact, obey
\begin{equation}
\partial_t a + \bm{u}\cdot\nabla a - \nu\nabla^2 a = 1, \qquad
\partial_t T + \bm{u}\cdot\nabla T + \nu\nabla^2 T = -1,
\label{eq:backwardexact}
\end{equation}
with zero wall values: the first is the mean-age equation of tracer-age theory~\cite{Delhez1999,HallHaine2002}, and the second its time-reversed, backward counterpart~\cite{CalabresePorporato2015}. The age current, $\bm{J}_a=\bm{u}\,a-\nu\nabla a$, times $G$, is a streamwise momentum current, whose diffusive part is the viscous stress. Since Eqs.~\eqref{eq:NSx} and \eqref{eq:backwardexact} for $a$ have the same operator and boundary conditions, $u=G\,a+u_\eta$ in every realization, where $u_\eta$ is the response to $\eta$ alone. 

Averaging over noise and flow,
\begin{equation}
U = G\,\bar a + \Pi, \qquad \Pi=\overline{u_\eta}:
\label{eq:Uexact}
\end{equation}
the noisy particles satisfy (H1) and (H2) exactly and would be the carriers of Sec.~\ref{sec:carriers} if $\Pi$ vanished, as in laminar flow (Sec.~\ref{sec:laminar}). In turbulent flow $\Pi\neq0$, because the fluctuating pressure gradient moves momentum between particles in a way correlated with their cross-stream motion, whereas the age changes only at the rate of the clock.

The particles also carry exactly any passive scalar with diffusivity $\nu$, uniform source and zero wall values, whose mean $\Theta$ obeys the age equation, so that
\begin{equation}
\Pi^+ = U^+ - \Theta^+ :
\label{eq:PiTheta}
\end{equation}
$\Pi$ is the dissimilarity between momentum and heat transfer at $Pr=1$~\cite{HasegawaKasagi2011}, which is known from DNS~\cite{PirozzoliBernardiniOrlandi2016,Pirozzoli2021,Pirozzoli2022}. Since momentum and scalar carry the same flux, $\Pi'/U'=1-(\nu+\nu_t)/(\nu+\alpha_t)$, with $\nu_t$ and $\alpha_t$ the eddy viscosity and diffusivity. $\Pi$ is therefore negligible up to the buffer layer, where $Pr_t=\nu_t/\alpha_t\approx1$, while in the logarithmic layer $Pr_t\approx0.85$ and the two logarithmic laws have $\kappa/\kappa_\theta=Pr_t$ ($\kappa=0.387$, $\kappa_\theta=0.459$ in the pipe~\cite{Pirozzoli2021,Pirozzoli2022}). In the pipe, $\Pi$ grows from about $5\%$ of the bulk velocity at $Re_\tau=500$ to about $8\%$ at $Re_\tau=6000$.

Since $\nabla\cdot\bm{u}=0$, the same argument for the bulk velocity gives $\Ub=G\langle\bar T\rangle+\Pi_b$, where $\Pi_b>0$ is the correlation between the pressure-gradient fluctuations and the time remaining before the next wall contact: pressure takes momentum from particles about to touch the wall and gives it to those that will stay away longest, so that momentum resides in the duct longer than the particles that carry it.

The carriers of momentum are therefore fluid particles with a reduced mixing. A jump from $y$ to $y'$ leaves the age of a particle unchanged, but pressure partly re-equilibrates its momentum, $u\to f\,u+(1-f)\,U(y')$, so that the mean balance becomes
\begin{equation}
\nu U''+\int f(y,y')\,W(y,y')\left[U(y')-U(y)\right]\dd y' = -G ,
\label{eq:accommodation}
\end{equation}
with $f$ symmetric and $f=Pr_t\approx0.85$ in the logarithmic layer, the jump analog of the relaxation toward the local mean velocity in the Langevin models of PDF methods~\cite{HaworthPope1986,Pope2000}.

\section{Numerical methods}
\label{app:numerics}

Equation~\eqref{eq:hierarchyeq} and its pipe counterpart were discretized with a cell-centered finite-volume method on a grid stretched as $\sinh$ toward the wall, with first cell of $0.15$ wall units and $1300$--$1500$ cells; the jump term was evaluated with the cell volumes as quadrature weights, which preserves the symmetry of the kernel and hence the uniform measure. For the pipe, an eddy of size $s$ relocates carriers uniformly in the area of the annulus $0<y<s$, $\pi(2Rs-s^2)$, so that the kernel per unit target area is $W=(\kappa u_\tau/\pi)[\Phi(R)-\Phi(\max(y,y'))]$, with $\Phi(s)=-1/(2qs^2)-1/(q^2s)+q^{-3}\ln[s/(q-s)]$ and $q=2R$, plus the outer relocation $\alpha u_\tau/(R\,\pi R^2)$; the same blocking factor is applied. The rough-wall problem, Eq.~\eqref{eq:killing}, was solved by Newton iterations starting from the smooth-wall solution. The roughness function was evaluated at $Re_\tau=5\times10^4$ as the mean shift of the profile for $\max(3k^+,100)<y^+<0.2Re_\tau$.

\end{document}